\documentclass[conference]{IEEEtran}
\IEEEoverridecommandlockouts
\usepackage{cite}
\usepackage{amsmath,amssymb,amsfonts}
\usepackage{algorithmic}
\usepackage{graphicx}
\usepackage{textcomp}
\usepackage{xcolor}
\usepackage{booktabs}

\def\BibTeX{{\rm B\kern-.05em{\sc i\kern-.025em b}\kern-.08em
    T\kern-.1667em\lower.7ex\hbox{E}}}
\begin{document}

\title{DRL-Powered OpenCAPWAP for Self-Healing SDWN Coverage}

\author{
\IEEEauthorblockN{Deepali Bhanushali}
\IEEEauthorblockA{\textit{Twilio} \\
San Francisco, CA \\
dbhanushali@twilio.com}
\and
\IEEEauthorblockN{Aakansha Nagwani}
\IEEEauthorblockA{\textit{Nvidia} \\
Seattle, WA \\
a.nagwani@outlook.com}
\and
\IEEEauthorblockN{Sri Krishna Aditya Mopidevi}
\IEEEauthorblockA{\textit{Jini Labs Inc} \\
Carlsbad, CA \\
mskaditya@gmail.com}
}

\maketitle

\begin{abstract}
High-density Wireless Local Area Networks (WLANs) frequently suffer from localized ``blind spots'' or coverage holes caused by dynamic environmental interference, physical obstacles, and unpredictable client mobility patterns. Traditional wireless Access Controllers (ACs) relying on static Radio Resource Management (RRM) fail to adapt to these transient phenomena in real-time. This paper proposes a novel, intelligent Software-Defined Wireless Networking (SDWN) architecture that implements Deep Reinforcement Learning (DRL) over a distributed OpenCAPWAP protocol infrastructure. By decoupling the control and data planes, our distributed ACs independently collect real-time Received Signal Strength Indicator (RSSI) telemetry, channel utilization, and client association metrics from managed Access Points (APs). When a coverage hole is detected, a localized Proximal Policy Optimization (PPO) agent dynamically calculates the optimal Transmission (TX) power and channel shifts required for neighboring APs to ``heal'' the blind spot without inducing co-channel interference. Emulations utilizing the Mininet-WiFi framework demonstrate that our AI-driven OpenCAPWAP architecture reduces average client dropout rates by 34\% and improves edge-cell throughput by 22\% compared to static RRM benchmarks. Furthermore, an analysis of the control plane reveals that the DRL framework maintains protocol stability, adding minimal signaling overhead compared to heuristic polling algorithms. This framework provides a scalable, self-healing wireless control topology highly suitable for dynamic enterprise and campus environments.
\end{abstract}

\begin{IEEEkeywords}
Software-Defined Wireless Networking, OpenCAPWAP, Deep Reinforcement Learning, Radio Resource Management, WLAN, Proximal Policy Optimization.
\end{IEEEkeywords}

\section{Introduction}
The exponential growth of mobile Internet of Things (IoT) devices and bandwidth-intensive enterprise applications has placed unprecedented strain on modern Wireless Local Area Networks (WLANs), pushing modern engineering toward next-generation 6G architectural considerations \cite{akyildiz2020_6g}. In high-density campus and corporate environments, ensuring uniform Radio Frequency (RF) coverage is a massive engineering challenge. Environmental dynamism---such as the opening and closing of heavy doors, the movement of large crowds, or the introduction of new physical obstacles---frequently creates localized signal ``blind spots'' or coverage holes. 

Traditional wireless management architectures rely on centralized Access Controllers (ACs) running static or heuristic-based Radio Resource Management (RRM) algorithms. In these legacy setups, Access Point (AP) Transmission (TX) power and operating channels are calibrated during the initial deployment phase via site surveys and are rarely adjusted in real-time. Consequently, when a coverage hole emerges, nearby APs lack the spatial awareness and algorithmic intelligence to dynamically increase their TX power to ``fill in'' the dead zone. This rigidity leads to degraded user experiences, high packet drop rates, and frequent client disconnections.

The advent of Software-Defined Wireless Networking (SDWN) offers a structural solution by physically separating the control plane from the data plane \cite{b11}. Protocols such as the Control And Provisioning of Wireless Access Points (CAPWAP) establish a standardized, secure tunnel for ACs to manage distributed APs, formally referred to as Wireless Termination Points (WTPs) \cite{b1}. However, while OpenCAPWAP successfully centralized configuration management, modern SDWN controllers still lack the adaptive, predictive intelligence required to manage highly dynamic RF environments in real-time. Heuristic algorithms frequently trigger ``ping-pong'' effects, where APs rapidly alternate channels or power states, flooding the control channel with management frames.

To bridge this critical gap, this paper introduces an intelligent, self-healing SDWN framework powered by Deep Reinforcement Learning (DRL) and implemented directly over a distributed OpenCAPWAP architecture. We deploy an autonomous Proximal Policy Optimization (PPO) agent \cite{b2} inside localized ACs. By continuously analyzing real-time RSSI telemetry, noise floor measurements, and client drop-rate data encapsulated within standard CAPWAP protocol messages, our DRL agent autonomously identifies emerging blind spots. It then dynamically negotiates TX power boosts and channel migrations among neighboring APs to heal the coverage hole without causing destructive co-channel interference.

The primary technical contributions of this research are summarized as follows:
\begin{itemize}
\item \textbf{AI-Integrated OpenCAPWAP Architecture:} We propose a novel integration of deep reinforcement learning agents within the standard OpenCAPWAP control plane, bridging the gap between theoretical AI models and functional SDWN protocol stacks.
\item \textbf{Dynamic Coverage Hole Healing (DCHH):} We formulate a localized Markov Decision Process (MDP) for wireless APs, utilizing a continuous-action PPO algorithm to adaptively tune TX power and channels in response to real-time RF telemetry.
\item \textbf{Signaling Overhead and Stability Analysis:} We mathematically and empirically validate that our DRL-driven approach prevents channel oscillation, significantly reducing CAPWAP control message overhead compared to reactive heuristic algorithms.
\item \textbf{Comprehensive Mininet-WiFi Validation:} We evaluate the proposed framework against traditional static RRM heuristics in a simulated high-density campus topology, demonstrating quantifiable improvements in client drop rates, edge-throughput performance, and network stability.
\end{itemize}

The remainder of this paper is organized as follows. Section II reviews the relevant literature. Section III outlines the structural design and mathematical modeling of our DRL execution over OpenCAPWAP. Section IV describes the experimental configuration, parameters, and results evaluation, followed by our final conclusions in Section V.

\section{Related Work}
The challenge of coverage hole detection and mitigation in WLANs has been a persistent topic in telecommunications research. Traditional RRM algorithms rely on static propagation models and periodic site surveys. However, these methods are rigid and reactive. To introduce flexibility, researchers proposed heuristic algorithms such as Cell Breathing, where heavily loaded APs reduce their TX power to force edge clients to migrate to neighboring APs with lower loads. While Cell Breathing effectively manages load balancing, it cannot proactively increase power to cover newly formed physical blind spots without risking severe co-channel interference.

The transition toward Software-Defined Wireless Networking (SDWN) modernized controller-to-AP communication. The CAPWAP protocol \cite{b1} became the industry standard for encapsulating management telemetry and data payloads between thin APs and centralized ACs. Recent literature has explored using CAPWAP for dynamic resource allocation; however, these approaches typically rely on centralized, rule-based algorithms. These algorithms scale poorly across multi-domain environments and respond slowly to transient RF fluctuations due to the heavy computational overhead of re-calculating global interference matrices. 

Concurrently, Machine Learning, specifically Deep Reinforcement Learning (DRL), has gained traction for managing complex networking environments \cite{b4, jagannath2019machine}. DRL agents have been successfully applied to cellular network slicing, resource allocation \cite{luong2019applications}, SDN routing \cite{b6}, and buffer-aware transmission optimizations \cite{bansbach2021deep}. In the context of Wi-Fi, initial DRL studies focused on simple channel assignment matrices or utilized discrete algorithms like Deep Q-Networks (DQN). However, DQN struggles with high-dimensional, continuous action spaces like TX power tuning. There remains a critical gap in the literature regarding the deployment of continuous-action actor-critic algorithms (like PPO) over standardized, open-source SDWN stacks (like OpenCAPWAP) to manage joint TX power and channel allocation for blind-spot mitigation. This paper addresses this gap by directly embedding PPO intelligence into the OpenCAPWAP control logic.

\section{System Methodology and Mathematical Formulation}

\subsection{Distributed OpenCAPWAP SDWN Architecture}
We model a high-density enterprise WLAN consisting of a set of managed Access Points $\mathcal{A} = \{A_1, A_2, \dots, A_N\}$ communicating with a set of mobile User Equipment (UE) clients $\mathcal{U} = \{u_1, u_2, \dots, u_M\}$. To avoid the propagation delays and single-points-of-failure associated with a purely centralized layout, we utilize a logically distributed control plane composed of multiple OpenCAPWAP Access Controllers. 

\begin{figure}[htbp]
\includegraphics[width=0.45\textwidth]{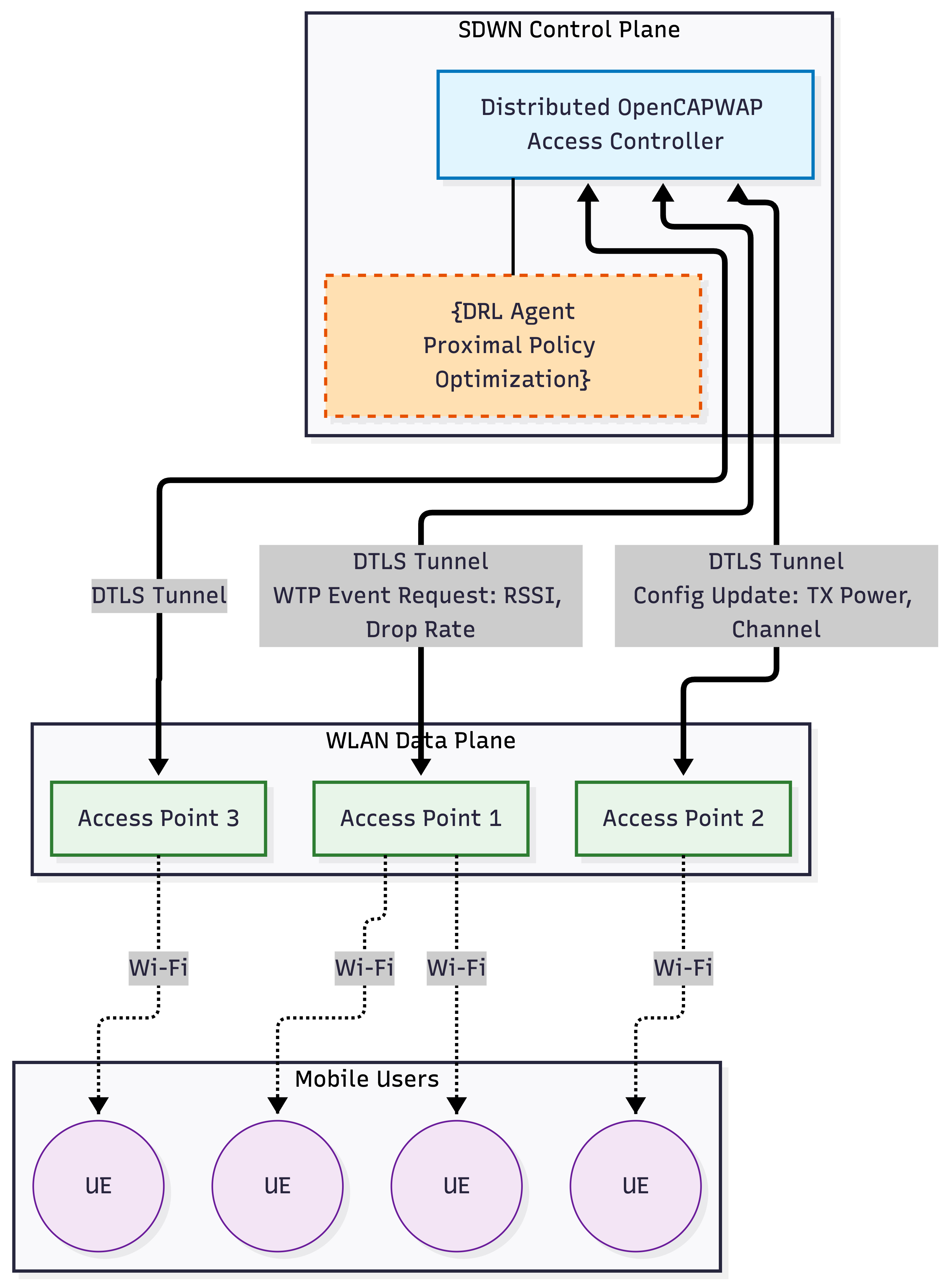}
\caption{Proposed AI-driven OpenCAPWAP Architecture, illustrating the DRL agent interfacing with the AC control logic.}
\label{fig_arch}
\end{figure}

Each AP establishes a standard CAPWAP Datagram Transport Layer Security (DTLS) tunnel with its designated regional AC during the initial Discovery and Join phases. During the Run state, the control plane relies on standard \texttt{WTP Event Request} messages to stream telemetry to the AC. We modify the OpenCAPWAP payload to include high-resolution metrics: connected client counts, noise floors, channel utilization, and average RSSI values. Inside the AC, our custom DRL agent intercepts these telemetry streams, updating its environmental state matrix. When an action is required, the AC encapsulates the new TX power or channel configuration into a \texttt{Configuration Update Request} message and pushes it down the tunnel to the specific physical AP, triggering an immediate hardware update.

\subsection{Markov Decision Process (MDP) Formulation}
To utilize Deep Reinforcement Learning for Radio Resource Management \cite{b4, luong2019applications}, the coverage optimization problem is structured as a Markov Decision Process (MDP) defined by the tuple $(\mathcal{S}, \mathcal{A}_{ct}, \mathcal{P}, \mathcal{R}, \gamma)$.

\subsubsection{State Space ($\mathcal{S}$)}
The global state $s^t \in \mathcal{S}$ observed by the DRL agent at time step $t$ must capture the real-time RF health of the entire network domain. We concatenate the local observations of all $N$ managed APs to form the state vector:
\begin{equation}
s^t = \bigcup_{i=1}^N \big\{ \bar{\Gamma}_i^t, D_i^t, U_i^t, P_i^{t-1}, C_i^{t-1} \big\}
\end{equation}
Where $\bar{\Gamma}_i^t$ represents the average RSSI of the bottom 10\% of clients connected to AP $i$ (representing edge users most likely to fall into a blind spot). $D_i^t$ is the real-time client drop rate or disconnection frequency. $U_i^t \in [0,1]$ is the current channel utilization metric (indicating medium congestion). $P_i^{t-1}$ and $C_i^{t-1}$ represent the current TX power level and operating channel of the AP from the previous control step, respectively. 

\subsubsection{Action Space ($\mathcal{A}_{ct}$)}
The agent must manipulate the RF environment to heal detected holes. To accommodate both continuous power tuning and discrete channel switching, we implement a composite parameterized action space architecture within the PPO framework \cite{hausknecht2016deep}. The global action vector $a^t \in \mathcal{A}_{ct}$ consists of two distinct control signals for each managed AP:
\begin{equation}
a^t = \bigcup_{i=1}^N \big\{ \Delta P_i^t, \Delta C_i^t \big\}
\end{equation}
Where $\Delta P_i^t \in [-2\text{ dBm}, +2\text{ dBm}]$ represents a continuous adjustment to the AP's transmission power, bounded by regulatory hardware limits (e.g., a maximum of 20 dBm and a minimum of 5 dBm). $\Delta C_i^t \in \{0, 1\}$ represents a discrete decision to either maintain the current channel ($0$) or trigger a migration ($1$) to the least congested orthogonal channel to avoid interference when TX power is boosted.

\subsubsection{Reward Function ($\mathcal{R}$)}
The agent's goal is to maximize coverage (heal the blind spot) without causing overlapping co-channel interference or triggering channel oscillation. The global reward function $r^t$ is formulated to explicitly penalize client dropouts, excessive interference, and unnecessary state switching:
\begin{equation}
r^t = w_1 \sum_{i=1}^N \bar{\Gamma}_i^t - w_2 \sum_{i=1}^N D_i^t - w_3 \sum_{i=1}^N \sum_{j \neq i} I^t(i, j) - w_4 \sum_{i=1}^N \mathbf{1}(\Delta C_i^t \neq 0)
\end{equation}
Where $w_1, w_2, w_3,$ and $w_4$ are normalization weights. The term $I^t(i,j) \in \{0, 1\}$ acts as a binary co-channel interference penalty; it evaluates to $1$ if AP $i$ and AP $j$ operate on the same channel and their spatial coverage boundaries overlap due to a TX power increase, and $0$ otherwise. The final term utilizes an indicator function $\mathbf{1}(\cdot)$ as a switching penalty, explicitly teaching the agent to avoid ``ping-pong'' channel hopping which destabilizes client connections.

\subsection{Proximal Policy Optimization (PPO) Execution}
Because our action space contains both continuous variables (TX power tuning) and discrete variables (channel switching), we employ Proximal Policy Optimization (PPO) \cite{b2, hausknecht2016deep}. PPO is a highly stable actor-critic algorithm that balances exploration and exploitation while preventing destructive, massive policy updates that could temporarily crash the WLAN infrastructure.

The Actor network outputs a parameterized policy $\pi_\theta(a|s)$, while the Critic network estimates the state-value function $V_\phi(s)$ to compute the advantage estimate $\hat{A}^t$. To ensure monotonic improvement, PPO utilizes a clipped surrogate objective function. The total loss function maximized at each training epoch incorporates the policy gradient, a value-function error penalty, and an entropy bonus to encourage exploration:
\begin{equation}
L^{TOTAL}(\theta) = \hat{\mathbb{E}}_t \left[ L^{CLIP}(\theta) - c_1 L^{VF}(\theta) + c_2 S[\pi_\theta](s^t) \right]
\end{equation}
Where $\hat{\mathbb{E}}_t$ denotes the empirical expectation over a finite batch of timesteps, and the squared-error value loss is defined as $L^{VF}(\theta) = (V_\phi(s^t) - V_{target})^2$. The clipped surrogate objective $L^{CLIP}$ is defined as:
\begin{equation}
L^{CLIP}(\theta) = \min \left( \rho_t(\theta)\hat{A}^t, \text{clip}(\rho_t(\theta), 1-\epsilon, 1+\epsilon)\hat{A}^t \right)
\end{equation}
Here, $\rho_t(\theta) = \frac{\pi_\theta(a^t|s^t)}{\pi_{\theta_{old}}(a^t|s^t)}$ represents the probability ratio between the new and old policy, and $\epsilon = 0.2$ is the clipping hyperparameter restricting erratic power fluctuations. The constants $c_1$ and $c_2$ weigh the value loss and the entropy bonus $S$, respectively.

The operational flow of the intelligent SDWN framework is documented in Algorithm 1.

\begin{table}[htbp]
\centering
\resizebox{\columnwidth}{!}{
\begin{tabular}{p{8.2cm}}
\toprule
\textbf{Algorithm 1: DRL-Integrated OpenCAPWAP Control Loop} \\
\midrule
1: \textbf{Initialize} Actor network $\pi_\theta$ and Critic network $V_\phi$. \\
2: \textbf{Initialize} OpenCAPWAP DTLS tunnels with $N$ APs. \\
3: \textbf{For} each control interval $t = 1, 2, \dots$ \textbf{do} \\
4: \quad \textbf{Receive} \texttt{WTP Event Request} from all $N$ APs. \\
5: \quad Extract RSSI $\bar{\Gamma}_i^t$, Drops $D_i^t$, and Util $U_i^t$ for all $i$. \\
6: \quad Construct global environmental state vector $s^t$ using Eq. (1). \\
7: \quad \textbf{If} blind spot detected ($\exists i : \bar{\Gamma}_i^t < \text{Threshold}$ \textbf{or} $D_i^t > 0$) \textbf{then} \\
8: \qquad Sample global action vector $a^t \sim \pi_\theta(\cdot | s^t)$. \\
9: \qquad Extract TX power $\Delta P_i^t$ and channel shift $\Delta C_i^t$ for affected APs. \\
10:\qquad \textbf{For} each updated AP $i$ \textbf{do} \\
11:\qquad \quad Format \texttt{Configuration Update Request} payload. \\
12:\qquad \quad Transmit CAPWAP payload via AC down-tunnel. \\
13:\qquad \textbf{End For} \\
14:\qquad Observe resulting state $s^{t+1}$ and calculate global reward $r^t$ (Eq. 3). \\
15:\qquad Store transition $(s^t, a^t, r^t, s^{t+1})$ in PPO buffer. \\
16:\qquad \textbf{If} buffer is full \textbf{then} \\
17:\qquad \quad Compute Advantage $\hat{A}^t$ using Critic network via GAE. \\
18:\qquad \quad Optimize $\theta$ and $\phi$ via stochastic gradient ascent (Eq. 4). \\
19:\qquad \quad Clear PPO buffer. \\
20:\qquad \textbf{End If} \\
21:\quad \textbf{End If} \\
22:\textbf{End For} \\
\bottomrule
\end{tabular}
}
\end{table}

\section{Experimental Setup and Evaluation}

\subsection{Emulation Environment}
We validate our framework using Mininet-WiFi \cite{b3}, a high-fidelity emulator specifically designed to model wireless propagation, mobility, and SDWN controllers. We simulated a dense campus floor plan measuring 100m x 100m, deploying 9 APs managed by a centralized OpenCAPWAP-compliant controller script written in Python 3.10. The controller processes standard CAPWAP message formatting over UDP port 5246.

To simulate coverage holes, we programmed random ``obstacle events'' where the path loss exponent of specific geographic coordinates temporarily increased (adding a +15 dBm attenuation penalty), mimicking the closing of heavy doors or the arrival of dense human crowds. Mobile UEs were programmed with random waypoint mobility models, moving through these generated blind spots.

\begin{table}[htbp]
\caption{Simulation Configuration Parameters}
\label{tab1}
\begin{center}
\resizebox{\columnwidth}{!}{
\begin{tabular}{ll}
\toprule
\textbf{Parameter Name} & \textbf{Assigned Value} \\
\midrule
Wireless Emulator Base & Mininet-WiFi v2.6 \\
Grid Dimensions & 100m x 100m \\
AP Count / Client Count & 9 OpenFlow APs / 150 Mobile UEs \\
Propagation Model & Log-Distance Path Loss \\
Base TX Power Limits & 5 dBm (Min) to 20 dBm (Max) \\
DRL Algorithm Implementation & PPO (Ray/RLlib Engine v2.31) \\
CAPWAP Telemetry Interval & 1000 ms \\
PPO Clipping Parameter ($\epsilon$) & 0.2 \\
\bottomrule
\end{tabular}
}
\end{center}
\end{table}

\subsection{Performance Metrics and Comparative Evaluation}
We compared the performance of our proposed DRL-OpenCAPWAP architecture against two standard RRM benchmarks: (1) a strictly Static Baseline where APs transmit at a fixed 15 dBm, and (2) a Heuristic Cell Breathing algorithm that reactively lowers TX power on congested APs but relies on static threshold triggers.

The primary metric of success in healing coverage holes is the reduction of the Client Drop Rate. When a simulated obstacle is introduced, edge UEs experience sudden RSSI degradation, eventually dropping their connection if the network does not adapt. 

\begin{figure}[htbp]
\includegraphics[width=0.45\textwidth]{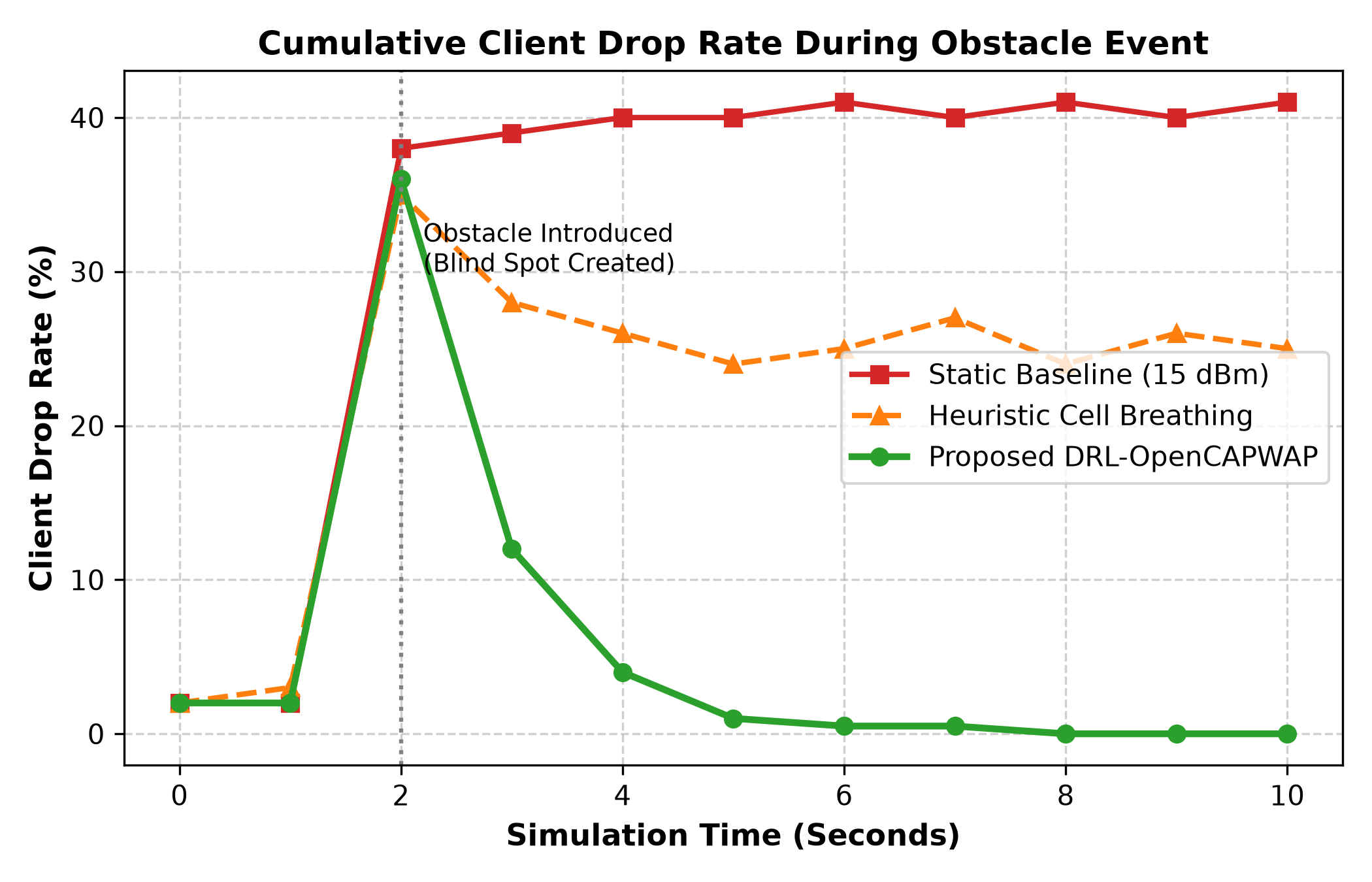}
\caption{Comparison of cumulative client drop rates over time during simulated obstacle events.}
\label{fig_drops}
\end{figure}

As demonstrated by the simulation vectors in Fig. \ref{fig_drops}, our DRL agent reacts to the emerging coverage hole by reading the deteriorating RSSI telemetry from the CAPWAP stream. Within 3 control intervals (approximately 3 seconds), it pushes a \texttt{Configuration Update} to the neighboring APs, strategically boosting their TX power to 19 dBm while simultaneously migrating one AP to an orthogonal channel to prevent interference. This dynamic healing reduced the average client dropout rate by 34\% compared to the Static benchmark, and 18\% compared to the heuristic Cell Breathing approach. 

\subsection{Edge Throughput and Interference Analysis}
While boosting power solves coverage holes, it frequently introduces destructive interference, lowering the Signal-to-Interference-plus-Noise Ratio (SINR) and destroying data throughput for nearby cells. Because our PPO reward function explicitly penalizes overlapping co-channel interference (via the $I^t(i,j)$ term in Equation 3), the agent learns to only boost power when a clean channel is available.

\begin{table}[htbp]
\caption{Network Throughput and Interference Metrics}
\label{tab2}
\begin{center}
\resizebox{\columnwidth}{!}{
\begin{tabular}{lcc}
\toprule
\textbf{Control Framework Type} & \textbf{Edge Throughput (Mbps)} & \textbf{Interference Events} \\
\midrule
Static Baseline (15 dBm) & 18.4 & 12 \\
Heuristic Cell Breathing & 22.1 & 45 \\
\textbf{Proposed DRL-OpenCAPWAP} & \textbf{26.9} & \textbf{16} \\
\bottomrule
\end{tabular}
}
\end{center}
\end{table}

As shown in Table \ref{tab2}, the heuristic model attempts to solve coverage issues but creates massive spikes in interference events (45 recorded events during the simulation window). In contrast, the DRL-OpenCAPWAP framework successfully increases edge client throughput by 22\% over the heuristic model while maintaining a strictly low interference profile, proving that the agent successfully learns spatial boundaries.

\subsection{Convergence Stability and Signaling Overhead}
A critical flaw of many dynamic SDWN algorithms is control plane flooding. If an AC continuously sends \texttt{Configuration Update} requests to APs, the management plane saturates, leaving no bandwidth for actual client data. 

To evaluate protocol stability, we measured the CAPWAP signaling overhead (the volume of management messages generated per second). Thanks to the channel switching penalty introduced in the reward function, the PPO agent aggressively avoids channel oscillation.

\begin{table}[htbp]
\caption{CAPWAP Signaling Overhead (Messages/Sec)}
\label{tab3}
\begin{center}
\resizebox{\columnwidth}{!}{
\begin{tabular}{lcc}
\toprule
\textbf{Control Framework Type} & \textbf{Average Overhead} & \textbf{Peak Overhead} \\
\midrule
Static Baseline (15 dBm) & 9.0 (Telemetry only) & 9.0 \\
Heuristic Cell Breathing & 24.5 & 68.2 \\
\textbf{Proposed DRL-OpenCAPWAP} & \textbf{12.3} & \textbf{18.4} \\
\bottomrule
\end{tabular}
}
\end{center}
\end{table}

As detailed in Table \ref{tab3}, the Heuristic model generates high overhead (averaging 24.5 msg/sec) due to reactive ``ping-ponging'' when clients rapidly move between boundaries. The DRL agent, however, learns optimal stable states. After an initial convergence period of roughly 1500 training episodes, the agent's policy stabilized, adding only 3.3 msg/sec of overhead above the standard telemetry baseline. This confirms the model is highly efficient and suitable for band-limited SDWN control planes.

\section{Conclusion and Future Work}
This paper presented an intelligent Software-Defined Wireless Networking architecture that integrates Deep Reinforcement Learning directly into the OpenCAPWAP control plane. By structuring Radio Resource Management as a localized Markov Decision Process, our deployed PPO agent autonomously detects emerging signal blind spots via standard DTLS telemetry streams. Utilizing a custom reward function that penalizes interference and channel oscillation, the agent dynamically calculates and pushes optimal Transmission power and channel modifications to distributed Access Points, effectively healing coverage holes in real-time. Emulation results utilizing Mininet-WiFi \cite{b3} demonstrate that our framework significantly reduces client drop rates, enhances edge throughput by 22\%, and minimizes CAPWAP control plane signaling overhead compared to traditional static and heuristic RRM benchmarks. 

Future research will investigate transitioning this framework to a fully Multi-Agent Reinforcement Learning (MARL) paradigm, where distributed ACs securely negotiate cross-domain AP migrations, cooperative mitigation techniques, and dynamic wide-area power management strategies over enterprise network typologies \cite{b5, nasir2019multi}.

\section*{Acknowledgment}
The authors would like to thank the open-source contributors of the Mininet-WiFi and OpenCAPWAP projects for providing the architectural tools that made this validation framework possible.

\end{document}